\documentclass[11pt,a4paper]{article}
\usepackage[utf8]{inputenc}
\usepackage[T1]{fontenc}
\usepackage{lmodern}
\usepackage[a4paper,margin=2.5cm]{geometry}
\usepackage{microtype}
\usepackage[english]{babel}
\usepackage{csquotes}
\usepackage{enumitem}
\usepackage[table]{xcolor}
\usepackage{amsmath,amssymb}
\usepackage{graphicx}
\usepackage{booktabs}
\usepackage{array}
\usepackage{tabularx}
\usepackage{ragged2e}
\usepackage{multirow}
\usepackage{xurl}
\usepackage{caption}
\usepackage{placeins}
\usepackage{float}
\usepackage[numbers,square,sort&compress]{natbib}
\usepackage[hidelinks]{hyperref}
\usepackage{titlesec}
\usepackage{tikz}
\usetikzlibrary{positioning,fit,backgrounds,arrows.meta,calc}
\definecolor{figNavy}{RGB}{31,56,128}
\tikzset{
  fbox/.style={draw=figNavy, line width=0.9pt, rounded corners=3pt, fill=white,
    align=center, inner sep=4pt, font=\sffamily\small},
  fboxk/.style={fbox, draw=black},
  farr/.style={-{Latex[length=2.6mm]}, line width=1pt, draw=black},
  farrn/.style={-{Latex[length=2.6mm]}, line width=1pt, draw=figNavy},
  fdash/.style={line width=0.9pt, draw=figNavy, dash pattern=on 4pt off 3pt},
  pics/factory/.style={code={
    \fill (-0.45,-0.32) -- (-0.45,0.02) -- (-0.22,0.16) -- (-0.22,0.02) -- (0.01,0.16)
      -- (0.01,0.02) -- (0.24,0.16) -- (0.24,0.42) -- (0.40,0.46) -- (0.40,-0.32) -- cycle;
    \foreach \x in {-0.34,-0.11,0.12} \fill[white] (\x,-0.16) rectangle ++(0.12,0.09);
  }},
  pics/ship/.style={code={
    \fill (-0.48,-0.04) -- (0.48,-0.04) -- (0.34,-0.32) -- (-0.36,-0.32) -- cycle;
    \foreach \x/\y in {-0.04/0.00,0.16/0.00,0.36/0.00,0.06/0.14,0.26/0.14}
      \fill (\x-0.09,\y) rectangle ++(0.18,0.12);
    \fill (-0.36,0.00) rectangle (-0.18,0.22);
    \fill (-0.30,0.22) rectangle (-0.25,0.34);
    \draw[white, line width=0.6pt] (-0.40,-0.17) -- (0.40,-0.17);
  }},
  pics/warehouse/.style={code={
    \fill (-0.44,-0.34) -- (-0.44,0.12) -- (0,0.38) -- (0.44,0.12) -- (0.44,-0.34) -- cycle;
    \fill[white] (-0.28,-0.30) rectangle (0.28,0.08);
    \foreach \y in {-0.20,-0.08,0.04} \fill (-0.26,\y) rectangle (0.26,\y+0.07);
    \foreach \x in {-0.13,0,0.13} \fill[white] (\x-0.012,-0.30) rectangle (\x+0.012,0.08);
  }},
  pics/cart/.style={code={
    \draw[line width=1.6pt, line cap=round, line join=round]
      (-0.48,0.30) -- (-0.34,0.30) -- (-0.20,-0.14) -- (0.34,-0.14);
    \fill (-0.30,0.20) -- (0.44,0.20) -- (0.34,-0.08) -- (-0.21,-0.08) -- cycle;
    \foreach \x in {-0.17,-0.04,0.09,0.22,0.35} \fill[white] (\x-0.02,0.15) rectangle ++(0.04,0.04);
    \foreach \x in {-0.13,0.0,0.13,0.26} \fill[white] (\x-0.02,0.05) rectangle ++(0.04,0.04);
    \fill (-0.12,-0.27) circle (0.065);
    \fill (0.26,-0.27) circle (0.065);
  }},
  pics/people/.style={code={
    \foreach \x/\s in {-0.26/0.8,0.26/0.8,0/1} {
      \begin{scope}[shift={(\x,\s*0.02-0.02)}, scale=\s]
        \fill (0,0.17) circle (0.12);
        \fill (-0.21,-0.30) -- (-0.21,-0.12) arc (180:0:0.21) -- (0.21,-0.30) -- cycle;
      \end{scope}}
  }},
}
\newcolumntype{L}[1]{>{\RaggedRight\arraybackslash\hyphenpenalty=10000\exhyphenpenalty=10000}p{#1}}
\newcolumntype{Y}{>{\RaggedRight\arraybackslash\hyphenpenalty=10000\exhyphenpenalty=10000}X}
\titlespacing*{\section}{0pt}{12pt}{6pt}
\titlespacing*{\subsection}{0pt}{10pt}{5pt}
\setlist[itemize]{topsep=3pt,itemsep=2pt,leftmargin=1.5em}
\setlist[enumerate]{topsep=3pt,itemsep=2pt,leftmargin=1.7em}
\hypersetup{pdftitle={The EU Cyber Resilience Act and OEM-Based Smart Devices. Why Top-Level SBOMs Are Not Enough},pdfauthor={Peter Mandl, Andreas Knauer},pdfkeywords={Cyber Resilience Act, software bill of materials, SBOM, consumer IoT, smart home devices, OEM supply chain, software supply chain security, vulnerability management, vulnerability reporting, VEX, CSAF}}

\title{The EU Cyber Resilience Act and OEM-Based Smart Devices\\[0.5em]
\Large Why Top-Level SBOMs Are Not Enough}

\author{
{\normalsize Peter Mandl}\\[-1pt]
{\small Munich University of Applied Sciences}\\
{\small Munich, Germany}\\[-1pt]
{\footnotesize\texttt{peter.mandl@hm.edu}}
\and
{\normalsize Andreas Knauer}\\[-1pt]
{\small Hama GmbH \& Co KG}\\
{\small Monheim, Germany}\\[-1pt]
{\footnotesize\texttt{andreas.knauer@hama.de}}
}
\date{}
\begin{document}
\maketitle

\begin{abstract}
European companies often buy smart devices from original
equipment manufacturers (OEMs) outside the EU and sell them
under their own brand. Under the Cyber Resilience Act (CRA),
such a company is the manufacturer, even if the OEM develops
and maintains the product. This creates a particular challenge
because the manufacturer depends on technical information
from its suppliers to fulfil its cybersecurity obligations.
A software bill of materials (SBOM) provides an important
basis for this purpose, but its legally required minimum
coverage may not be sufficient for reliable vulnerability
assessment. This paper examines the resulting information
gap by combining a regulatory analysis with selected
empirical studies on SBOM generation, firmware composition
and vulnerability detection. Based on these findings,
we derive two complementary conceptual frameworks that
describe SBOM quality in three dimensions and product-specific
vulnerability assessment in four dimensions. The results
highlight the need for versioned component inventories,
vulnerability statements backed by evidence and additional
technical checks where supplier information is insufficient.
\end{abstract}

\section{Introduction and Method}

Connected consumer devices consist of hardware, firmware and
third-party libraries. Many of them also depend on mobile apps
and cloud services. European companies often buy complete
platforms from an original equipment manufacturer (OEM) or
original design manufacturer (ODM) outside the EU. In such
cases, the supplier usually has the technical knowledge,
while the European company that sells the device under its
own brand carries the legal responsibility. Because suppliers
reuse the same components for many customers, a single
vulnerability can affect devices of several brands. Wang
et al.\ analysed more than 4,700 smart home devices through
their companion apps and found 324 likely vulnerable devices
from 73 vendors \cite{Wang2019Mirror}.

The Cyber Resilience Act (CRA) applies to products with
digital elements made available on the Union market
\cite{CRA2024}. It requires manufacturers to document
components, handle vulnerabilities and provide security
updates. However, a software bill of materials (SBOM)
that covers only the minimum required dependencies may
lack the information needed to assess vulnerabilities in
a specific product. This creates a gap between the
documentation required by the CRA and the technical
information a manufacturer needs to fulfil its obligations.
The gap is particularly relevant when product development
and firmware maintenance are outsourced to an OEM.

Earlier legal studies have examined the regulatory approach
of the CRA, its treatment of open-source software,
vulnerability coordination and compliance
\cite{Chiara2025,vantSchip2025,RuohonenTimmers2025,Teichmann2026}.
This paper focuses on the own-brand case under
Article~3(13), in which the European manufacturer depends
on an external supplier for technical information. We
examine the relationship between the regulatory requirements,
the quality of available component information and the
technical evidence needed for product-specific vulnerability
assessment.

The contribution of this paper is to establish a link
between the regulatory requirements of the CRA and the
technical information needed to fulfil them. We introduce
two complementary conceptual frameworks. The SBOM quality
framework distinguishes completeness, currency and
reliability. The vulnerability assessment framework
distinguishes component identification, vulnerability
applicability, product-specific exploitability and evidence
of active exploitation. Together, these frameworks provide
a structured basis for evaluating supplier information and
determining where additional technical evidence is needed.
We use them to derive technical and contractual requirements
for cooperation between European manufacturers and their
OEM suppliers.

Our method combines regulatory analysis with a
literature-based technical assessment. We interpret the
relevant provisions by their wording, context and purpose,
taking official guidance and technical specifications into
account. We draw on selected empirical studies on component
identification, firmware analysis and vulnerability
assessment. The literature is selected according to its
relevance to the research question. Laws, guidance and
standards are considered as of 8 December 2026.

Section~2 examines the obligations under the CRA.
Section~3 analyses SBOM quality and the technical
limitations of component identification. Section~4
develops the framework for product-specific vulnerability
assessment and examines its implications for OEM supply
chains. Section~5 discusses the results, identifies
directions for future research and presents the conclusions.

\section{Regulatory Requirements and Manufacturer Responsibility}
For European vendors of OEM-based smart devices, the CRA
creates a particular challenge because legal responsibility
and technical knowledge often reside with different companies.
The obligations of a company under the CRA depend on its
legal role. This section examines the scope of the CRA,
the responsibilities of the economic operators and the
requirements for component documentation, security updates
and vulnerability reporting. These requirements form the
regulatory basis for the subsequent analysis of SBOM quality
and product-specific vulnerability assessment.

\subsection{Product Scope and Legal Roles}
Under Article 2(1), the CRA covers products with digital elements whose intended purpose or reasonably foreseeable use includes a direct or indirect data connection to a device or network. Typical connected sockets, cameras and door locks therefore fall within its scope. Under Article 3(2), remote data processing solutions are also part of the product if the manufacturer develops them, or has them developed under its responsibility, and if the product cannot perform one of its functions without them. The regulated product can therefore include cloud software as well as firmware \cite{CRA2024,ECGuidance2026}. Important and critical product categories listed in Annexes III and IV must follow specific conformity assessment procedures \cite{ImplReg2025}.

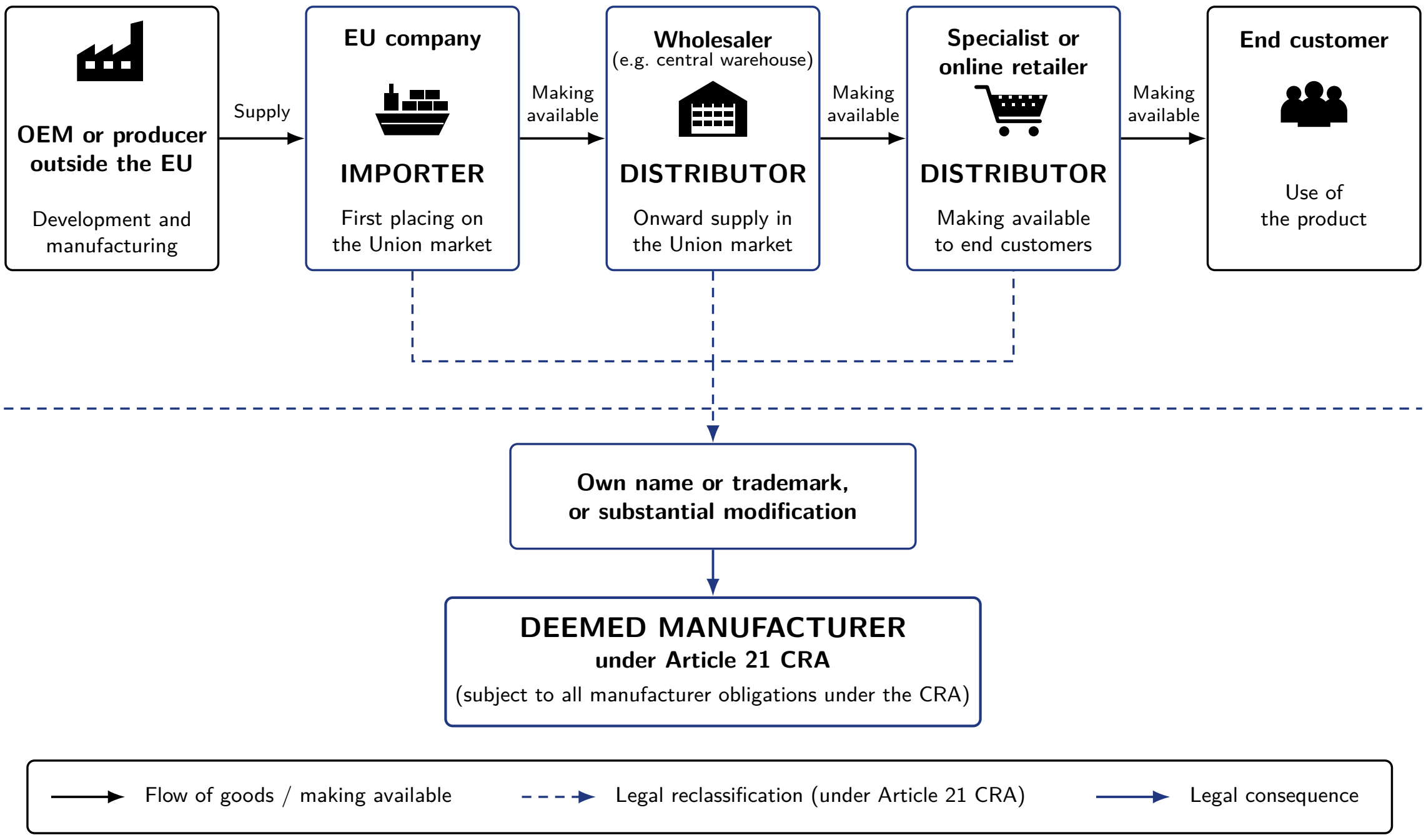
\begin{figure}[!htbp]
    \centering
    \resizebox{0.94\linewidth}{!}{%
\begin{tikzpicture}[x=1cm, y=1cm, font=\sffamily]
  \def\bw{3.15cm}\def\bh{3.9cm}
  \foreach \n/\x/\s in {oem/0/fboxk, imp/4.45/fbox, whs/8.9/fbox, ret/13.35/fbox, cus/17.8/fboxk}
    \node[\s, minimum width=\bw, minimum height=\bh] (\n) at (\x,0) {};
  \node[font=\sffamily\small\bfseries, align=center] at ($(oem.center)+(0,-0.15)$) {OEM or producer\\outside the EU};
  \node[font=\sffamily\footnotesize, align=center] at ($(oem.south)+(0,0.55)$) {Development and\\manufacturing};
  \node[font=\sffamily\small\bfseries, align=center] at ($(imp.north)+(0,-0.5)$) {EU company};
  \node[font=\sffamily\small\bfseries, align=center] at ($(whs.north)+(0,-0.5)$) {Wholesaler};
  \node[font=\sffamily\scriptsize, align=center] at ($(whs.north)+(0,-0.82)$) {(e.g.\ central warehouse)};
  \node[font=\sffamily\small\bfseries, align=center] at ($(ret.north)+(0,-0.68)$) {Specialist or\\online retailer};
  \node[font=\sffamily\small\bfseries, align=center] at ($(cus.north)+(0,-0.5)$) {End customer};
  \pic[scale=1.15] at ($(oem.north)+(0,-0.75)$) {factory};
  \pic[scale=1.15] at ($(imp.north)+(0,-1.55)$) {ship};
  \pic[scale=1.15] at ($(whs.north)+(0,-1.55)$) {warehouse};
  \pic[scale=1.15] at ($(ret.north)+(0,-1.55)$) {cart};
  \pic[scale=1.15] at ($(cus.north)+(0,-1.45)$) {people};
  \foreach \n/\r in {imp/IMPORTER, whs/DISTRIBUTOR, ret/DISTRIBUTOR}
    \node[font=\sffamily\bfseries] at ($(\n.south)+(0,1.45)$) {\r};
  \node[font=\sffamily\footnotesize, align=center] at ($(imp.south)+(0,0.6)$) {First placing on\\the Union market};
  \node[font=\sffamily\footnotesize, align=center] at ($(whs.south)+(0,0.6)$) {Onward supply in\\the Union market};
  \node[font=\sffamily\footnotesize, align=center] at ($(ret.south)+(0,0.6)$) {Making available\\to end customers};
  \node[font=\sffamily\footnotesize, align=center] at ($(cus.south)+(0,0.95)$) {Use of\\the product};
  \foreach \a/\b/\l in {oem/imp/Supply, imp/whs/{Making\\available}, whs/ret/{Making\\available}, ret/cus/{Making\\available}} {
    \draw[farr] (\a.east) -- (\b.west);
    \node[font=\sffamily\scriptsize, align=center, anchor=south] at ($(\a.east)!0.5!(\b.west)+(0,0.12)$) {\l};
  }
  \def\yj{-3.3}
  \draw[fdash] (imp.south) -- (imp.south |- 0,\yj) -- (ret.south |- 0,\yj) -- (ret.south);
  \draw[fdash] (whs.south) -- (whs.south |- 0,\yj);
  \draw[fdash] (-1.6,-4.0) -- (19.4,-4.0);
  \node[fbox, minimum width=6.0cm, minimum height=1.55cm, font=\sffamily\small\bfseries] (own) at (8.9,-5.3)
    {Own name or trademark,\\or substantial modification};
  \draw[fdash, -{Latex[length=2.6mm]}] (whs.south |- 0,\yj) -- (own.north);
  \node[fbox, line width=1.1pt, minimum width=7.6cm, minimum height=1.9cm] (man) at (8.9,-7.75)
    {\textbf{\large DEEMED MANUFACTURER}\\[1pt] \textbf{under Article 21 CRA}\\[2pt]
     \footnotesize (subject to all manufacturer obligations under the CRA)};
  \draw[farrn] (own.south) -- (man.north);
  \def\yl{-9.75}
  \coordinate (ls) at (-0.9,\yl);
  \draw[farr] (ls) -- ++(1.1,0);
  \node[anchor=west, font=\sffamily\footnotesize] (l1) at (0.35,\yl) {Flow of goods / making available};
  \draw[fdash, -{Latex[length=2.6mm]}] ($(l1.east)+(0.9,0)$) -- ++(1.1,0) coordinate (e2);
  \node[anchor=west, font=\sffamily\footnotesize] (l2) at ($(e2)+(0.15,0)$) {Legal reclassification (under Article 21 CRA)};
  \draw[farrn] ($(l2.east)+(0.9,0)$) -- ++(1.1,0) coordinate (e3);
  \node[anchor=west, font=\sffamily\footnotesize] (l3) at ($(e3)+(0.15,0)$) {Legal consequence};
  \begin{scope}[on background layer]
    \node[fboxk, fit=(ls)(l1)(l2)(l3), inner xsep=10pt, inner ysep=7pt] {};
  \end{scope}
\end{tikzpicture}}
    
    \caption{Supply chain and possible change of role under Article~21 CRA.}
    \label{fig:cra_roles_chain}
\end{figure}

The legal role depends on how a product is sold, not on who actually develops it. A company that has a product designed, developed or manufactured and sells it under its own name or trademark is a manufacturer under Article 3(13). An importer is established in the EU and places a product on the market that carries the brand of a manufacturer outside the EU. Distributors make products available further down the supply chain. An authorised representative is established in the Union
and acts on behalf of the manufacturer under a written
mandate. Under Article~18, its tasks include keeping
conformity documentation available and cooperating with
market surveillance authorities. Core manufacturer
obligations remain with the manufacturer. Under Article 21, an importer or distributor becomes a manufacturer if it sells a product under its own brand or makes a substantial modification to a product already on the market. Table~\ref{tab:roles} summarises these roles, and Figure~\ref{fig:cra_roles_chain} shows how a role can change \cite{CRA2024}.

\begin{table}[!htbp]
\centering\small
\renewcommand{\arraystretch}{1.22}
\setlength{\tabcolsep}{6pt}
\caption{Legal roles and principal obligations under the CRA.}\label{tab:roles}
\begin{tabularx}{\linewidth}{@{}L{3.1cm} Y Y@{}}
\toprule
\textbf{Role} & \textbf{Typical arrangement} & \textbf{Principal obligations} \\
\midrule
Manufacturer & Own-brand vendor, including outsourced OEM development & Risk assessment, documentation, vulnerability handling, updates and reporting (Arts. 13--14) \\
\addlinespace[2pt]
Importer & First placing on the Union market under a non-EU manufacturer's brand & Conformity checks, information and corrective action (Art. 19) \\
\addlinespace[2pt]
Distributor & Onward supply of products already placed on the market & Verification, information and cooperation (Art. 20) \\
\addlinespace[2pt]
Authorised representative & Written mandate from manufacturer & Assigned tasks without general transfer of manufacturer responsibility (Art. 18) \\
\bottomrule
\end{tabularx}
\end{table}

Before placing a product on the market, importers must check the conformity assessment, the technical documentation and the required markings. If they learn of a vulnerability, they must inform the manufacturer without undue delay, and they must act if a product does not conform. Under Article 19(6), they keep the EU declaration of conformity for ten years or for the support period, whichever is longer, and they must provide the technical documentation on request. In this role they do not have to create their own SBOM, although access to component and update information makes their duties easier. A company that sells a product under its own brand is in a different position. It must meet all manufacturer obligations, whether or not the OEM provides the documentation.
\subsection{Risk Assessment, Components and Documentation}
The CRA entered into force on 10 December 2024.
Chapter IV (Articles~35 to~51), which governs the
notification and operation of conformity assessment
bodies, has applied since 11 June 2026. The reporting
obligations under Article~14 have applied since
11 September 2026. They require manufacturers to report
actively exploited vulnerabilities and severe incidents
affecting product security. Most other provisions,
including the general manufacturer obligations under
Article~13, apply from 11 December 2027. Under the
transitional rules of Article~69, products placed on
the market before that date are generally subject to
the new requirements only if they undergo a substantial
modification. However, the reporting obligations under
Article~14 also apply to these products \cite{CRA2024}.

Article 13(2) to (4) requires a documented cybersecurity risk assessment, which must be updated as needed during the support period. Article 13(5) requires due diligence when third-party components are integrated, including non-commercial open-source software. Recital 34 names checks of component conformity, security updates, vulnerability databases and additional security tests as suitable measures. Article 13(8) requires that vulnerabilities in the product and its components are handled effectively. These obligations stay with the manufacturer even if development is outsourced \cite{CRA2024}.

Annex I Part II point 1 requires manufacturers to identify
and document vulnerabilities and components. This includes
an SBOM in a commonly used, machine-readable format covering
\enquote{at the very least the top-level dependencies of the
products} \cite{CRA2024}. This is a minimum requirement.
It does not explicitly require a complete graph of transitive
dependencies. Article 3(39) defines the SBOM as a formal
record of components and their supply chain relationships.
Under Article~31 and Annex VII, the SBOM is part of the
technical documentation. Annex VII point 8 allows market
surveillance authorities to request it under certain
conditions, but the CRA does not generally require
manufacturers to publish it.

The difference between direct and transitive dependencies
matters because a direct dependency can introduce further
components that the manufacturer has not explicitly selected.
This is particularly relevant in software ecosystems with
automated dependency management. Examples include npm,
a package manager for JavaScript, and Maven, a build and
dependency management tool widely used for Java. Both
automatically resolve transitive dependencies.
Zimmermann et al.\ show for the npm ecosystem how much
implicit trust results from transitive dependencies
\cite{Zimmermann2019}. Mir et al.\ show for the Maven
ecosystem that many vulnerable projects are affected
only through transitive dependencies \cite{Mir2023}.
An SBOM limited to top-level dependencies may therefore
omit components that are relevant to vulnerability handling.
The level of detail needed for reliable vulnerability
assessment depends on the characteristics of the product
and may exceed the legal minimum.

The CRA does not specify individual SBOM data fields.
Article~13(24) empowers the European Commission to define
the format and elements of an SBOM through implementing
acts \cite{CRA2024}. Technical guidelines already provide
more detailed specifications. Part 2 of BSI TR-03183
defines required data fields for the SBOM itself and for
each component. These include the SBOM creator and
timestamp, component creator, name, version, filename,
dependencies, distribution licences and cryptographic
hash values. The guideline also specifies component
properties and the recursive resolution of dependencies
within the scope of delivery. Part 3 covers vulnerability
reports and notifications \cite{BSITR031832,BSITR031833}. ENISA complements these guidelines with its Technical
Advisory for Software Bill of Materials, which provides
practical guidance on SBOM implementation and use
\cite{ENISASBOM2026}.

SPDX 3.0 and CycloneDX 1.7 are standardised formats for
exchanging SBOM information. SPDX 3.0 has been standardised as
ISO/IEC 5962:2026, replacing ISO/IEC 5962:2021. CycloneDX 1.7 is specified in the
second edition of ECMA-424 \cite{ISO5962,ECMA424}. The horizontal EN~40000 series
addresses terminology and cybersecurity lifecycle
principles \cite{EN40000}. Under Article~27, a harmonised
standard provides a presumption of conformity only
after its reference has been published in the Official
Journal of the European Union. This presumption is
limited to the requirements covered by the standard.
Technical guidelines and exchange formats therefore
provide a basis for implementing the CRA but do not
constitute binding CRA requirements in themselves.

\subsection{Support and Reporting}
Under Article~13(8), the support period must reflect the expected lifetime of the product and what users can reasonably expect. It must generally be at least five years, unless the product is expected to be used for a shorter time. Kustosch et al.\ found that users expect most types of smart devices to be used for more than five years \cite{Kustosch2025}.

The CRA distinguishes the support period from the availability of previously released security updates and the retention of technical documentation. Article~13(9) requires each security update issued during the support period to remain available for at least ten years after its release or for the remainder of the support period, whichever is longer. Article~13(13) requires manufacturers to retain the technical documentation and the EU declaration of conformity for at least ten years after placing the product on the market or for the support period, whichever is longer. These obligations require long-term access to OEM documentation, security updates and the infrastructure needed to distribute them \cite{CRA2024}.

Under Article~14, a manufacturer that becomes aware of an
actively exploited vulnerability in its product must notify
the Computer Security Incident Response Team (CSIRT)
designated as coordinator and the European Union Agency
for Cybersecurity (ENISA) simultaneously. The coordinating
CSIRT handles vulnerability and incident notifications at
the national level. ENISA supports cybersecurity cooperation
at the Union level \cite{CRA2024}. An early warning is due without undue delay and at the latest within 24 hours. A vulnerability notification follows within 72 hours, and a final report within 14 days after a fix or mitigation is available. Severe incidents have their own reporting rules, including a final report within one month after the incident notification. Article 3(42) defines an actively exploited vulnerability by reference to reliable evidence that a malicious actor has exploited it without the permission of the system owner \cite{CRA2024}. Notifications are submitted through ENISA's single reporting platform under Article 16 \cite{ENISASRP}. In Germany, the BSI acts as the coordinating CSIRT \cite{CRADG2026}.

The Commission's non-binding guidance, in Section 9.1, separates an initial assessment from the reporting obligation. For vulnerabilities in third-party components, it describes cases in which reporting is not mandatory because the vulnerability cannot be exploited in the manufacturer's product or has not been exploited there \cite{ECGuidance2026}. This interpretation must be kept apart from the wording of Article 14 and from the general duty to handle vulnerabilities. A scanner finding alone does not answer the reporting question. At the same time, a manufacturer cannot delay a notification for further investigation once it has become aware in the legal sense. The 24-hour deadline is not a deadline for investigating every scanner finding.
Other laws may apply in parallel. Radio equipment must meet the cybersecurity requirements of the RED until the CRA applies in full \cite{RED2022,RED2026Repeal}. Product safety, product liability, NIS~2 and data protection law each impose their own obligations \cite{GPSR2023,PLD2024,NIS22022,GDPR2016}. This paper does not analyse them further.

\FloatBarrier
\section{SBOM Quality and Technical Limitations}

The CRA defines minimum requirements for component
documentation, but meeting these requirements does not
necessarily ensure that an SBOM provides sufficient
information for vulnerability assessment. This section
examines empirical studies on SBOM generation and
firmware analysis to identify the technical limitations
of existing approaches. Based on these findings, we
develop a conceptual framework that distinguishes
three dimensions of SBOM quality.

\subsection{Empirical Evidence from SBOM Generation and Firmware}

Balliu et al.\ studied six SBOM tools on 26 Java projects
and found that different tools report different dependencies
for the same project \cite{Balliu2023}. Halbritter and Merli
evaluated open-source SBOM tools for Python, TypeScript, C
and Rust. They found gaps in component coverage and
dependency information. They also identified shortcomings
in meeting the minimum SBOM data requirements defined by
the US National Telecommunications and Information
Administration (NTIA) \cite{Halbritter2024}. Although these
requirements are not legally binding under the CRA, they
provide a useful technical reference for assessing SBOM
quality. Wang et al.\ examined 55,444 SBOMs generated by
six tools from 3,287 real-world repositories over time.
They identified persistent problems with compliance,
consistency and accuracy \cite{Wang2026}. In an experiment
with container images, the choice of SBOM generation tool
affected vulnerability detection more than the choice of
exchange format \cite{ODonoghue2024}. Studies of industrial
practice also identify SBOM maintenance and verification
as unresolved challenges \cite{Xia2023,Stalnaker2024}.

Firmware studies show why component reuse matters for smart
devices. Costin et al.\ unpacked about 32,000 firmware images.
They found 38 previously unknown vulnerabilities in 693
images and showed how shared components spread vulnerabilities
across vendors \cite{Costin2014}. Zhao et al.\ identified
584 third-party components in 34,136 firmware images, with
128,757 vulnerability occurrences linked to 429 distinct
CVEs \cite{Zhao2022}. These findings highlight the importance
of component transparency for consumer IoT devices and
support the rationale behind the SBOM requirements of the CRA.

Reconstructing the component inventory independently also
has limitations. Firmware analysis can identify components
and some of their relationships, but not always the full
build structure. In a benchmark of 11 tools that detect
third-party libraries in C/C++ binaries, average recall
was below 60 per cent and precision around 75 per cent
\cite{Liu2026}. C/C++ code is often copied or modified
instead of being used as a package, so matching by version
number alone can be unreliable \cite{Woo2023}. Dependency
data from package repositories may also differ from the
build that the OEM actually shipped. A reconstructed
inventory should therefore show whether each piece of
information comes from the OEM, was observed in the
firmware, was taken from an external source or was inferred.

\subsection{Three Dimensions of SBOM Quality}

\begin{figure}[!htbp]
\centering
\resizebox{0.73\linewidth}{!}{%
\begin{tikzpicture}[
    x=1cm,
    y=1cm,
    dimension/.style={
        draw=black,
        fill=white,
        rounded corners=2pt,
        align=center,
        minimum width=4.8cm,
        minimum height=1.6cm,
        inner sep=4pt,
        font=\small
    },
    core/.style={
        draw=black,
        fill=white,
        rounded corners=2pt,
        align=center,
        minimum width=3.1cm,
        minimum height=1.2cm,
        inner sep=4pt,
        font=\small
    }
]

\node[dimension] (completeness) at (0,2.3)
    {\textbf{Completeness}\\[3pt]
     All relevant components\\
     and dependencies};

\node[core] (quality) at (0,0)
    {\textbf{SBOM Quality}\\
     Framework};

\node[dimension] (currency) at (-3.9,-2.0)
    {\textbf{Currency}\\[3pt]
     Match with the assessed\\
     product release};

\node[dimension] (reliability) at (3.9,-2.0)
    {\textbf{Reliability}\\[3pt]
     Correct and verifiable\\
     component information};

\draw[black, line width=0.6pt]
    (completeness.south) -- (quality.north);

\draw[black, line width=0.6pt]
    (quality.south west) -- ([xshift=8mm]currency.north);

\draw[black, line width=0.6pt]
    (quality.south east) -- ([xshift=-8mm]reliability.north);

\end{tikzpicture}%
}
\caption{Proposed SBOM quality framework.}
\label{fig:sbomquality}
\end{figure}
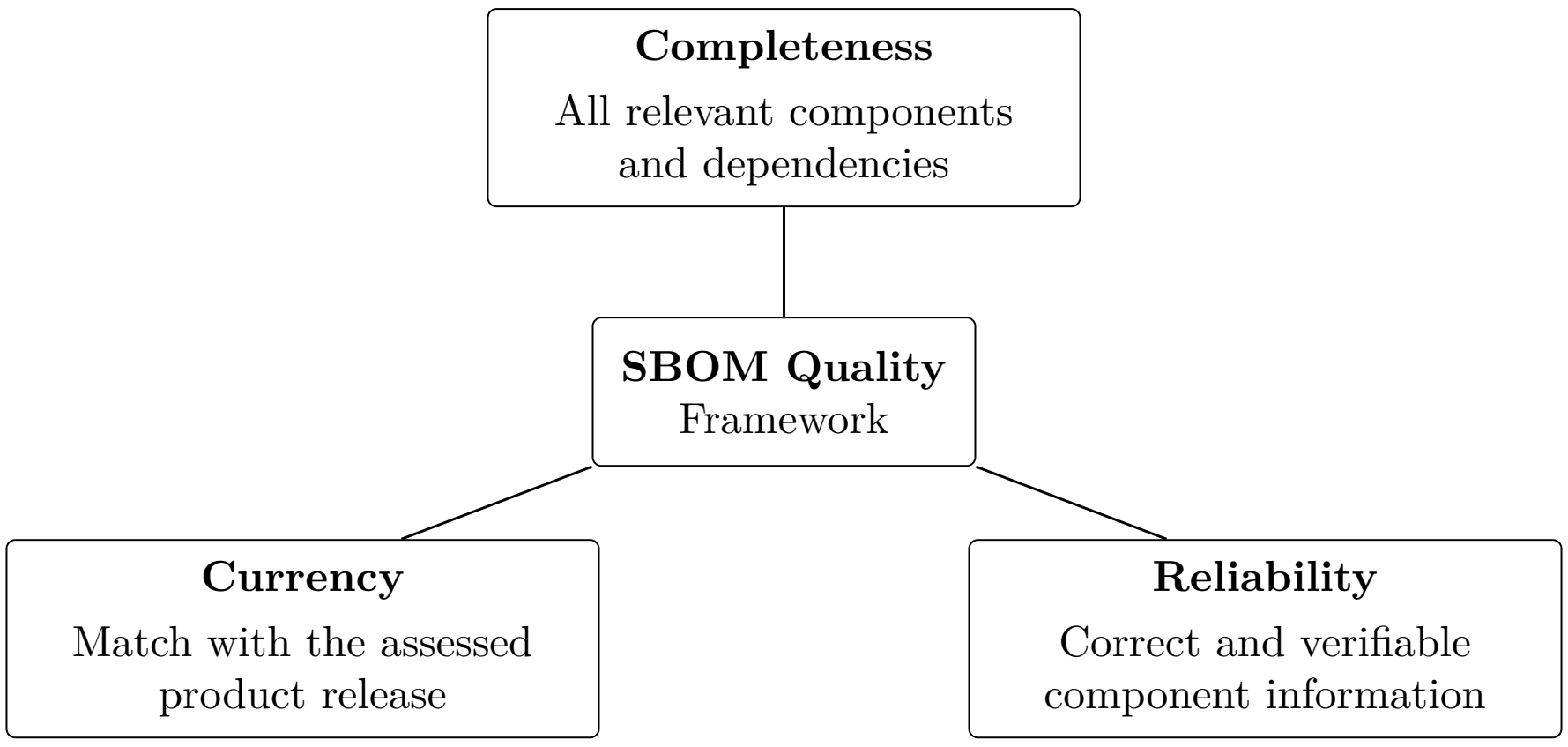

An SBOM is the output of a specific tool and process.
Its existence does not guarantee the quality of the
component information. Based on the empirical literature,
we propose a framework that distinguishes three complementary
dimensions of SBOM quality. Figure~\ref{fig:sbomquality}
illustrates the framework.

Completeness describes whether the inventory includes all
relevant components and dependencies. Currency describes
whether the inventory matches the product release under
assessment. Reliability describes whether component names,
versions and relationships are correct and supported by
evidence. Each dimension addresses a different aspect of
SBOM quality. A complete inventory of an older release
may be outdated. A current inventory may omit embedded
libraries or contain incorrect component information.
Table~\ref{tab:quality} provides verification questions
and examples of technical evidence for each dimension.

\begin{table}[!htbp]
\centering\small
\renewcommand{\arraystretch}{1.22}
\setlength{\tabcolsep}{6pt}
\caption{SBOM quality dimensions and verification examples.}
\label{tab:quality}
\begin{tabularx}{\linewidth}{@{}L{2.7cm} Y Y@{}}
\toprule
\textbf{Dimension} & \textbf{Verification question} & \textbf{Example evidence} \\
\midrule
Completeness
& Does the SBOM include all relevant components and dependencies?
& Build records, supplier SBOM, firmware analysis \\
\addlinespace[2pt]
Currency
& Does the SBOM match the product version under review?
& Firmware version, hash, release manifest \\
\addlinespace[2pt]
Reliability
& Are component names, versions and dependencies correct and verifiable?
& Package metadata, binary analysis, supporting records \\
\bottomrule
\end{tabularx}
\end{table}

The three dimensions provide a structured basis for
assessing SBOM quality without reducing it to a single
score. For an OEM product, the assessment can start with
the supplier's inventory and compare it with build records
or firmware evidence. Differences between these sources
should be investigated. The extent of verification depends
on component criticality, product exposure and the quality
of the supplier's information.

The proposed framework helps manufacturers identify gaps
in their component information and determine where additional
technical evidence is needed. An inventory of top-level
dependencies may be sufficient for some assessments but
insufficient for others. The minimum SBOM coverage required
by the CRA is therefore a starting point for vulnerability
assessment rather than a guarantee of adequate information.

\FloatBarrier
\section{Vulnerability Assessment in OEM Supply Chains}

A reliable component inventory provides the basis for
vulnerability assessment. However, identifying a vulnerable
component does not establish whether the vulnerability can
be exploited in a specific product release. This section
examines the technical evidence needed for such an assessment
and derives information requirements for OEM supply chains.

\subsection{From Component Identification to Exploitation Evidence}

Vulnerability information comes from many sources and is
enriched at different stages \cite{MandlMandl2026}.
The EUVD collects information on vulnerabilities and
mitigations. OSV links vulnerabilities to packages, versions
or commits. The NVD adds severity ratings and other metadata
to CVE records \cite{EUVD,OSVSchema,NVD}. Since April 2026,
NIST has enriched only selected CVEs, resulting in incomplete
severity data \cite{NIST2026NVD}. CISA's Known Exploited
Vulnerabilities (KEV) catalog documents vulnerabilities
exploited in practice. EPSS estimates the probability of
observed exploitation activity within the next 30 days
\cite{CISAKEV,FIRSTEPSS,Jacobs2023}. None of these sources
alone establishes whether a specific product is affected
or whether a CRA reporting obligation exists.

Identifying a potentially vulnerable component does not
establish whether the vulnerable code is present or
exploitable. Build configuration, reachability, exposure,
attack conditions and mitigations all influence the
assessment. Ponta et al.\ combine static and dynamic
analysis to assess the reachability of vulnerable code
\cite{Ponta2020}. Ruan et al.\ demonstrate the importance
of build configuration for Linux kernel vulnerabilities
\cite{Ruan2024KernJC}. Failure to identify a reachable
path does not prove that no such path exists.

Empirical studies illustrate the difference between
scanner findings and product-specific vulnerability
applicability. Pashchenko et al.\ examined 200 widely
used Java libraries and found that about 20 per cent
of the vulnerable dependencies were not shipped with
the software \cite{Pashchenko2018}. Zhou et al.\ studied
2,414 open-source repositories. A manual analysis of
16 repositories confirmed only 9 of 113 findings from
Grype and Trivy. The remaining 104 findings (92.0 per cent)
were classified as false positives, mainly because the
vulnerable code was considered unreachable. This figure
represents a false discovery proportion rather than a
conventional false positive rate \cite{Zhou2026}.
Mir et al.\ found that fewer than one per cent of the
packages in their Maven dataset had a reachable call
path to vulnerable dependency code \cite{Mir2023}.
Although the quantitative results depend on the ecosystems
and methods studied, they demonstrate the importance of
assessing scanner findings in their technical context.

\subsection{Four Dimensions of Vulnerability Assessment}

\begin{figure}[!htbp]
\centering
\resizebox{0.87\linewidth}{!}{%
\begin{tikzpicture}[
    x=1cm,
    y=1cm,
    dimension/.style={
        draw=black,
        fill=white,
        rounded corners=2pt,
        align=center,
        minimum width=4.5cm,
        minimum height=1.8cm,
        inner sep=4pt,
        font=\small
    },
    core/.style={
        draw=black,
        fill=white,
        rounded corners=2pt,
        align=center,
        minimum width=4.0cm,
        minimum height=1.8cm,
        inner sep=4pt,
        font=\small
    }
]

\node[core] (assessment) at (0,0)
    {\textbf{Product-Specific}\\
     \textbf{Vulnerability}\\
     \textbf{Assessment}};

\node[dimension] (identification) at (0,2.7)
    {\textbf{Component Identification}\\[3pt]
     Component present in\\
     the product release};

\node[dimension] (applicability) at (-4.8,0)
    {\textbf{Vulnerability}\\
     \textbf{Applicability}\\[3pt]
     Affected implementation\\
     in the product};

\node[dimension] (exploitability) at (4.8,0)
    {\textbf{Product-Specific}\\
     \textbf{Exploitability}\\[3pt]
     Actual product conditions\\
     and attack prerequisites};

\node[dimension] (exploitation) at (0,-2.7)
    {\textbf{Evidence of Active}\\
     \textbf{Exploitation}\\[3pt]
     Reliable evidence relevant\\
     to the product};

\draw[black, line width=0.6pt]
    (identification.south) -- (assessment.north);

\draw[black, line width=0.6pt]
    (applicability.east) -- (assessment.west);

\draw[black, line width=0.6pt]
    (exploitability.west) -- (assessment.east);

\draw[black, line width=0.6pt]
    (exploitation.north) -- (assessment.south);

\end{tikzpicture}%
}
\caption{Proposed framework for product-specific
vulnerability assessment.}
\label{fig:assessment}
\end{figure}
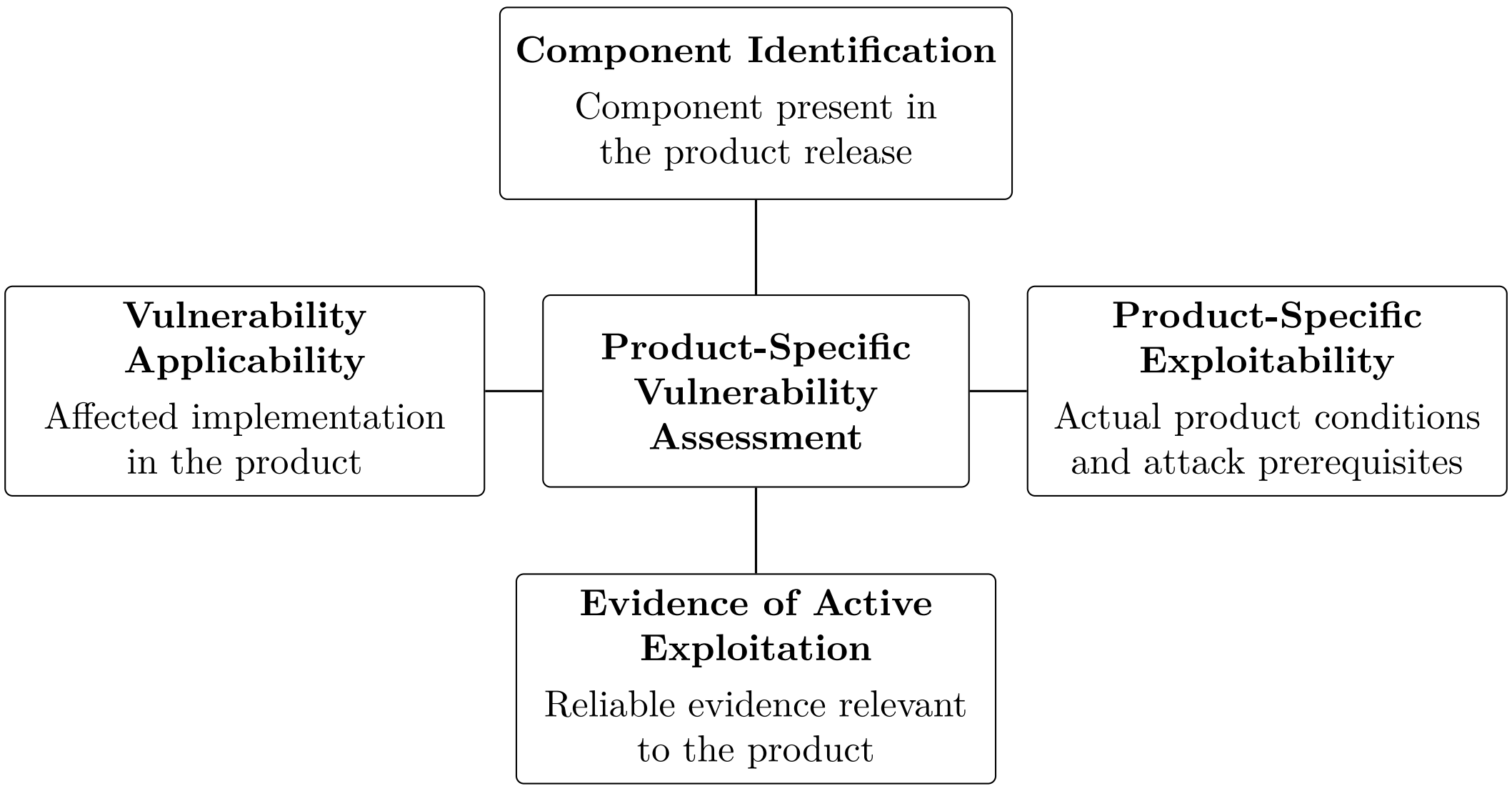

Based on these findings, we propose a framework with
four complementary dimensions of product-specific
vulnerability assessment. Figure~\ref{fig:assessment}
illustrates the framework.

Component identification establishes whether a component
is present in the product release. Vulnerability
applicability determines whether the affected implementation
is present. Product-specific exploitability examines
whether the vulnerability can be exploited under actual
product conditions. Evidence of active exploitation
concerns reliable information about actual exploitation
and its relevance to the product.
Table~\ref{tab:assessment} provides verification questions
and examples of technical evidence.

\begin{table}[!htbp]
\centering\small
\renewcommand{\arraystretch}{1.22}
\setlength{\tabcolsep}{6pt}
\caption{Vulnerability assessment dimensions and
verification examples.}
\label{tab:assessment}
\begin{tabularx}{\linewidth}{@{}L{3.6cm} Y Y@{}}
\toprule
\textbf{Dimension} & \textbf{Verification question} & \textbf{Example evidence} \\
\midrule
Component identification
& Is the component present in this release?
& SBOM, firmware analysis, build manifest \\
\addlinespace[2pt]
Vulnerability applicability
& Does the product contain the affected implementation?
& Version, patch and code information \\
\addlinespace[2pt]
Product-specific exploitability
& Can the vulnerability be exploited under actual
product conditions?
& Configuration, reachability, exposure, mitigations \\
\addlinespace[2pt]
Evidence of active exploitation
& What reliable exploitation evidence is available
and relevant to the product?
& Advisories, incident evidence, supplier reports \\
\bottomrule
\end{tabularx}
\end{table}

The four dimensions describe complementary information
needs rather than a fixed sequence of checks. Component
identification, applicability and exploitability support
general vulnerability handling. Evidence of active
exploitation is particularly relevant to reporting under
Article~14. The reporting decision also depends on the
applicable legal conditions and the time at which the
manufacturer becomes aware. External evidence of
exploitation may trigger an immediate investigation
even when component information is incomplete.

\subsection{VEX and Supplier Evidence}

An SBOM identifies components but does not establish
whether individual vulnerabilities affect the product.
The Vulnerability Exploitability eXchange (VEX) complements
the SBOM by communicating vulnerability status as affected,
not affected, fixed or under investigation. Standard
justifications include \enquote{component not present}
and \enquote{vulnerable code not in execute path}
\cite{CISAVEX2023}. The Common Security Advisory Framework
(CSAF) provides a machine-readable format for security
advisories and includes a VEX profile \cite{OASISCSAF20}.
Neither format is generally required by the CRA.

Component suppliers can provide VEX statements for their
components, while OEMs can assess vulnerabilities in the
context of the firmware they deliver. This allows OEMs
to share assessment results with several customers using
the same platform. The European manufacturer can build
on these findings but remains responsible for assessing
the complete product, including its configuration,
interfaces, mobile apps and cloud services. VEX provides
a structured way to document and communicate the results
at each level of the supply chain.

VEX complements release-based SBOM documentation through
event-driven vulnerability assessments. Relevant
vulnerability disclosures trigger investigations, and
new evidence or available fixes may require updated
statements even when the product has not changed
\cite{CISAWhenVEX2023}. VEX records an assessment but does
not prove its correctness. Its value depends on the
product scope, origin, supporting evidence and date.
Incomplete or contradictory information may require
additional technical checks. The absence of a VEX
statement does not establish that a product is unaffected.

All records need a clear link to the product state,
including the device model, hardware revision, firmware
release and relevant app or cloud versions. This link
ensures that component inventories, vulnerability
assessments and available fixes refer to the same
product state. Product changes may therefore require
a review of existing assessments.

\subsection{Technical and Contractual Arrangements}

The two frameworks developed in this paper provide a
basis for defining technical and contractual information
requirements in OEM supply chains. Supplier agreements
can establish access to the necessary information before
vulnerabilities become known. The following arrangements
are derived from the identified technical needs rather
than additional legal obligations.

An SBOM for each relevant product release forms the basis
of component transparency. Supplier agreements can define
component coverage, identifiers, versions, dependency
information and validation rules. Firmware hashes or
similar release identifiers link the inventory to the
delivered firmware. Access to supporting records enables
the manufacturer to investigate incomplete or contradictory
information through additional technical analysis.

Timely vulnerability handling requires information exchange
independent of regular release cycles. This includes
affected product versions, assessment results, mitigations
and available fixes. VEX and CSAF can support this exchange.
Defined responsibilities, contact points, escalation paths
and response times help manufacturers meet the reporting
deadlines under the CRA. Once the reporting conditions are
met, the manufacturer must not delay notification while
waiting for additional supplier information.

Long-term support requires clear responsibilities for
developing, testing, distributing and retaining security
updates throughout the applicable periods. These arrangements
also cover embedded third-party components, relevant cloud
services and the possible discontinuation of OEM support.
Importers benefit from access to the same information for
their own checks and cooperation duties, while their legal
obligations remain distinct from those of manufacturers.

\FloatBarrier
\section{Discussion and Conclusion}
A European company that sells an OEM-developed device under its own brand is the manufacturer under Article 3(13) CRA. It must handle vulnerabilities in the product. Since 11 September 2026, it must submit an early warning within 24 hours of becoming aware of an actively exploited vulnerability subject to Article~14. The CRA requires an SBOM covering at least the top-level dependencies. This paper asked whether this minimum gives the manufacturer the information it needs.

The minimum coverage alone cannot guarantee sufficient information. One issue is the quality of the SBOM itself. Section~3 described this quality in three dimensions. A good SBOM is complete, which means it lists all relevant components and dependencies. It is current, which means it describes the release that customers actually use. And it is reliable, which means its names, versions and relationships are correct and supported by evidence. The studies we reviewed show that each of these properties can fail, both for SBOMs created by tools and for SBOMs rebuilt from firmware. A minimum SBOM from an OEM does not guarantee any of them. A further issue concerns vulnerability assessment. Even a good SBOM does not tell the manufacturer whether a product is affected by a specific vulnerability. Section~4 described four complementary assessment dimensions. The component must be present in the release, and the vulnerable code must be part of the product. An attacker must be able to exploit the weakness under real conditions. Only reliable evidence of actual exploitation is relevant for the reporting obligation under Article 14. Scanners that compare version numbers with vulnerability databases only address the first of these dimensions. This is why the literature reports so many irrelevant findings.

For OEM-based smart devices, most of this information is held by the supplier. To meet the 24-hour deadline, the manufacturer needs it before a vulnerability becomes known. Asking the supplier only after disclosure can delay the assessment. We therefore recommend that manufacturers agree with their suppliers in advance on an SBOM for each release. They should also agree on structured statements, for example in VEX or CSAF format, that say whether a vulnerability affects a product version and why. Where the supplier's information is incomplete, the manufacturer must carry out its own technical checks. The two sets of dimensions help to decide where such checks are needed. They are a conceptual framework. Applying them to real OEM firmware, and comparing supplier SBOMs with independently rebuilt ones, would show how large the gap is in practice.

Meeting the minimum SBOM coverage required by the CRA is therefore not necessarily sufficient. Closing the gap is a task for the manufacturer's organisation and contracts. The legal responsibility stays with the own-brand manufacturer, no matter how much of the development the OEM does.

\FloatBarrier

\section*{Competing Interests}
Andreas Knauer works for Hama GmbH \& Co KG, a European company that sells consumer electronics and smart home products and sources devices from original equipment manufacturers. The views in this paper are those of the authors and not necessarily those of their employers. This work received no funding.

\section*{Note on Preparation}
AI-assisted tools were used in preparing and editing
the manuscript. The authors take full responsibility
for its scientific content and conclusions.

\end{document}